\documentclass[11pt,a4paper]{article}
\usepackage[margin=27mm]{geometry}
\usepackage{amsmath,amssymb,amsthm,bm,booktabs,graphicx}
\usepackage{placeins}
\usepackage[authoryear]{natbib}
\usepackage[hidelinks]{hyperref}
\newtheorem{theorem}{Theorem}[section]
\newtheorem{proposition}[theorem]{Proposition}
\DeclareMathOperator{\tr}{tr}

\newcommand{\E}{\mathbb E}
\newcommand{\transpose}{^{\top}}
\begin{document}

\title{Predictive risk estimation for dimension selection in repeated functional time series}
\author{Yuko Araki\\Graduate School of Information Sciences, Tohoku University, Sendai, Japan\\\texttt{yaraki@tohoku.ac.jp}}
\date{}
\maketitle
\begin{abstract}
We study how many principal component scores to retain when predicting a future spatial pattern in a new trial of a previously observed subject. We fit a common functional principal component basis and a separate linear transition for each subject. All candidates are scored on the same future scores using Gaussian predictive log loss. The same trials supply the common mean and basis, the transitions, and the residual covariances, and are also used to score the forecasts. We derive an information criterion that corrects the resulting bias in training loss, treating complete trials as the sampling units. Under fixed-dimensional conditions, its bias as an estimate of expected new-trial loss is $o(n^{-1})$ uniformly over a fixed candidate set, where $n$ is the total number of training trials. In simulations with few trials per subject, accounting for estimation of the common representation reduced bias at a fixed dimension but increased the mean absolute error of the risk difference studied. In four settings with small mean risk differences, it also increased mean loss on independent test trials after selection. In motor-task electroencephalography from 83 participants, the criterion selected 40 scores in every held-out split. The resulting 50-ms-ahead forecasts of retrospectively preprocessed EEG states had lower loss than a participant-specific cue-time mean in every split. Trial-level cross-validation selected fewer scores on average and achieved lower mean held-out loss.
\end{abstract}
\noindent\textbf{Keywords:} Functional principal components, model selection, predictive log loss, repeated trials.

\section{Introduction}
\begin{figure}[tbp]
\centering
\includegraphics[width=.96\linewidth]{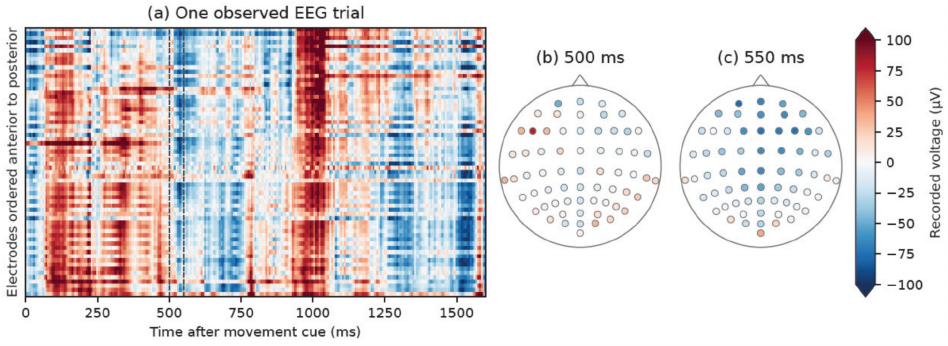}
\caption{Observed voltages at 64 scalp electrodes in one left-fist movement trial (PhysioNet, participant S001, run 3). The maps show the recorded voltages at 500 and 550 ms after the cue on the same scale.}
\label{fig:observed}
\end{figure}

Advances in measurement technology have made it possible to collect detailed data on phenomena that vary over time and space. We study how spatial patterns change over time when multiple trials are observed for the same individual. Treating the pattern at each time point as a function of location gives a time-ordered sequence of functions for each trial. Figure~\ref{fig:observed} illustrates this setting with scalp voltage maps recorded 50 ms apart during a trial in which a participant was cued on a screen to close the left fist. The voltage pattern changes within a trial, and the way it changes can differ across participants. Our aim is to predict a later pattern from the current one in a new trial for a participant represented in the training data.

Functional data analysis treats measurements taken over time or space as observations of functions \citep{ramsay2005}. We use functional principal component analysis (FPCA) to approximate each spatial pattern by a common mean plus a weighted sum of basis patterns, with the principal component scores as weights \citep{hall2006}. Multilevel FPCA uses separate sets of components to describe between-subject and within-subject variation \citep{di}. Our shared basis gives the scores the same spatial interpretation across subjects, and a separate transition matrix describes how each subject's scores evolve across their trials and time points. Although the leading components approximate individual patterns well, a component that explains little variance can still help predict a later pattern. This leads to the question of how many scores to retain in the transition.

Predictive factors and dynamic functional principal components use temporal dependence to construct low-dimensional representations \citep{kargin,hormann}. For age-specific mortality in Japanese prefectures, \citet{gao2019} apply dynamic FPCA to each prefecture's series of mortality curves and use a factor model to reduce the dimension of the scores. \citet{wang2027} use a sparse additive model to identify which prefectures and age ranges contribute to mortality forecasts. Both studies use dependence across parallel series to forecast future curves. In functional time series forecasting, \citet{aue} select the truncation dimension and autoregressive order jointly using a functional final prediction error criterion based on squared prediction error. They derive the criterion using population principal components and implement it with estimated components. In our setting of repeated trials nested within subjects, we fix the prediction horizon and assess new-trial forecasts by Gaussian predictive log loss. A candidate transition uses the first $K$ scores, and every candidate is evaluated in the response space spanned by the same first $d$ components.

The training trials provide the common mean and basis and the subject-specific transitions and residual covariances. Using the same trials to score these forecasts can bias the estimated risk on a new trial. Drawing on the generalized information criterion of \citet{konishi} and its application to functional regression by \citet{araki}, we derive a bias correction with complete trials as the sampling units. The Full criterion accounts for estimation of the common representation and the subject-specific forecast. Frozen computes the correction with the fitted mean and basis held fixed. Both criteria score the same fitted predictive distributions, so their difference isolates the contribution of estimating the common representation. Under fixed-dimensional regularity conditions, the expected value of Full differs from expected loss on a new trial by $o(n^{-1})$, uniformly over a fixed candidate set, where $n$ is the total number of training trials.

In simulations with few trials per subject, Full reduced bias at a fixed dimension while increasing the mean absolute error of the risk difference studied. In four settings with small mean risk differences, Full also gave slightly higher mean loss on independent trials after dimension selection. In the EEG application, both criteria selected the largest candidate dimension, $K=40$. The resulting forecasts had lower 50-ms-ahead loss than a participant-specific average at the same time after the cue in every held-out split. Trial-level cross-validation selected fewer components on average and achieved lower mean held-out loss. These comparisons distinguish the accuracy of estimating risk at a fixed dimension from prediction performance after dimension selection. Sections~2--4 develop the spatial representation, information criterion, and theory. Sections~5 and~6 present the simulations and the EEG application, and Section~7 discusses the findings.

\section{Representation and prediction model}

The two scalp voltage maps in Figure~\ref{fig:observed} are 50 ms apart. In a new trial, we want to use the map at 500 ms after the cue to predict the map at 550 ms, using other trials from the same participant for training. More generally, we predict the spatial pattern at time $t+\Delta$ from the pattern at time $t$ in the same trial, for a fixed prediction horizon $\Delta>0$. We give the patterns a common set of spatial coordinates and fit a separate transition for each subject. To compare transitions that use different numbers of coordinates, we evaluate all of them on the same set of future coordinates.

\subsection{Observations and common spatial coordinates}

Let $t_1<\cdots<t_S$ be the observation times shared by all subjects and trials, and write $\mathcal T=\{t_1,\ldots,t_S\}$. Subject $i=1,\ldots,N$ contributes $n_i$ independent trials, indexed by $j=1,\ldots,n_i$. Observations within a trial may be dependent. Let $\xi_1,\ldots,\xi_p$ be the common spatial locations. In the EEG example these are the electrode positions. For $\ell=1,\ldots,p$, let $x_{ij,\ell}(t)$ denote the measurement at location $\xi_\ell$ and time $t\in\mathcal T$ in trial $j$ of subject $i$. One spatial pattern is the vector
\[
\boldsymbol{x}_{ij}(t)
=\bigl(x_{ij,1}(t),\ldots,x_{ij,p}(t)\bigr)\transpose\in\mathbb R^p .
\]
One trial is the sequence $\bigl(\boldsymbol{x}_{ij}(t_1),\ldots,\boldsymbol{x}_{ij}(t_S)\bigr)$.

We approximate each pattern by a common mean plus a linear combination of a few spatial directions. Using the same directions for every subject gives each coordinate the same spatial meaning. We use functional principal component analysis (FPCA) on the fixed set of locations to find directions that minimize average squared reconstruction error \citep[Chapter~8]{ramsay2005}. Multilevel FPCA uses separate sets of directions to describe variation between and within subjects \citep{di}. In our setting, the pooled directions give us common coordinates in which to fit and compare subject-specific transitions.

In measuring reconstruction error, a location can be given more weight, for example if it represents a larger area. Let $W$ be a fixed diagonal matrix with positive entries $W_{\ell\ell}$ and let $\boldsymbol{y}_{ij}(t)=W^{1/2}\boldsymbol{x}_{ij}(t)$. Squared Euclidean distances in the $\boldsymbol y$ coordinates then weight location $\xi_\ell$ by $W_{\ell\ell}$. For EEG we use $W=I_p$. Averaging over trials and times within each subject lets us weight subjects equally even when their trial counts differ. Let $\lambda_i>0$ and $\kappa_s\geq 0$ be fixed subject and time weights satisfying $\sum_{i=1}^N\lambda_i=\sum_{s=1}^S\kappa_s=1$. Equal weighting gives $\lambda_i=1/N$ and $\kappa_s=1/S$. The pooled mean pattern and covariance of the transformed coordinates are
\begin{equation}
\begin{aligned}
\widehat{\boldsymbol{m}}
&=\sum_{i=1}^{N}\sum_{j=1}^{n_i}\sum_{s=1}^{S}\frac{\lambda_i\kappa_s}{n_i}\,\boldsymbol{y}_{ij}(t_s),\\
\widehat C
&=\sum_{i=1}^{N}\sum_{j=1}^{n_i}\sum_{s=1}^{S}\frac{\lambda_i\kappa_s}{n_i}\,
\boldsymbol{y}_{ij}(t_s)\boldsymbol{y}_{ij}(t_s)\transpose
-\widehat{\boldsymbol{m}}\widehat{\boldsymbol{m}}\transpose .
\end{aligned}
\end{equation}

We fix $1\leq d\leq p$ before fitting the candidate models. The first $d$ spatial directions define the common response space. We assume that the population covariance $C$ corresponding to $\widehat C$ has at least $d$ positive eigenvalues. Let $\widehat\rho_1\geq\cdots\geq\widehat\rho_p$ be the eigenvalues of $\widehat C$, with orthonormal eigenvectors $\widehat{\boldsymbol{q}}_1,\ldots,\widehat{\boldsymbol{q}}_p$. The leading $d$ eigenvectors form $\widehat Q_d=(\widehat{\boldsymbol{q}}_1,\ldots,\widehat{\boldsymbol{q}}_d)$, which satisfies
\[
\widehat C\widehat Q_d
=\widehat Q_d\operatorname{diag}(\widehat\rho_1,\ldots,\widehat\rho_d),
\qquad
\widehat Q_d\transpose\widehat Q_d=I_d.
\]
The coordinates of a pattern in this basis are its principal component scores
\[
\widehat{\boldsymbol{b}}_{ij}(t)
=\widehat Q_d\transpose\{\boldsymbol{y}_{ij}(t)-\widehat{\boldsymbol{m}}\}.
\]
The approximation in the original coordinates is
$W^{-1/2}\{\widehat{\boldsymbol{m}}+\widehat Q_d\widehat{\boldsymbol{b}}_{ij}(t)\}$.
The leading eigenvectors minimize the average squared reconstruction error in the $\boldsymbol y$ coordinates with the observation weights in (1). The fitted mean and basis are obtained from the training trials and used to represent both the current and the future observation in a new trial.

\subsection{Predicting retained scores with a linear transition}

The covariance in (1) uses each spatial pattern on its own. Principal components are therefore ordered by the variation they explain in a single pattern. A score with a small contribution to that variation can still be useful for predicting a later pattern \citep{hormann}. We compare transitions that use the first $K$ scores for $K$ in a fixed set $\mathcal K\subseteq\{1,\ldots,d\}$. We use the score-based forecasting construction of \citet{aue} within each subject's trials, with the prediction horizon fixed.

Temporal order enters when we form predictor--response pairs. Let $(u_r,u_r+\Delta)$, $r=1,\ldots,R$, denote the chosen pairs of times in $\mathcal T$, common to all trials. The EEG application uses 32 pairs, from $(0,0.05)$ to $(1.55,1.60)$ seconds. For candidate $K$, let $P_K=[\,I_K\;\;0_{K\times(d-K)}\,]$ extract the first $K$ scores, with $P_d=I_d$. In pair $r$ of trial $j$ of subject $i$, the current and future scores for fitting the transition are
\[
\boldsymbol{a}_{ijr}=P_K\widehat{\boldsymbol{b}}_{ij}(u_r),
\qquad
\boldsymbol{a}^+_{ijr}=P_K\widehat{\boldsymbol{b}}_{ij}(u_r+\Delta).
\]
For subject $i$, we predict the future scores by
\[
\boldsymbol{a}_{ijr}\longmapsto A_{i,K}\boldsymbol{a}_{ijr},
\qquad A_{i,K}\in\mathbb R^{K\times K}.
\]
We use one matrix across pairs and trials of a subject as a working approximation. The predictor has a zero intercept, so a pattern at the common mean is predicted to remain at that mean. Each of the $K$ rows of $A_{i,K}$ predicts one future score as a linear combination of the $K$ current scores, giving $K^2$ transition coefficients per subject. The same model fitted directly to all $p$ spatial coordinates would require $p^2$ coefficients per subject.

Let $\omega_r>0$ be the weight of pair $r$, with $\sum_{r=1}^R\omega_r=1$. Equal pair weights are $\omega_r=1/R$. The $\omega_r$ weights are used to fit and score the transitions, and the $\kappa_s$ weights in (1) are used to estimate the common representation. We fit $A_{i,K}$ by minimizing the weighted sum of squared differences between $\boldsymbol{a}^+_{ijr}$ and $A_{i,K}\boldsymbol{a}_{ijr}$ over subject $i$'s training pairs. We then set the remaining $d-K$ predicted score deviations to zero. When the weighted current-score moment matrix is invertible, the fitted transition and its embedding in $d$ coordinates are
\begin{equation}\label{eq:fit}
\begin{aligned}
\widehat A_{i,K}
&=
\left(\sum_{j=1}^{n_i}\sum_{r=1}^{R}\omega_r \boldsymbol{a}^+_{ijr}\boldsymbol{a}_{ijr}\transpose\right)
\left(\sum_{j=1}^{n_i}\sum_{r=1}^{R}\omega_r \boldsymbol{a}_{ijr}\boldsymbol{a}_{ijr}\transpose\right)^{-1},\\
\widehat B_{i,K}&=P_K\transpose\widehat A_{i,K}P_K .
\end{aligned}
\end{equation}
The embedded matrix $\widehat B_{i,K}$ has rank at most $K$. For a current score vector $\boldsymbol b$, the predicted future scores are $\widehat B_{i,K}\boldsymbol b$. Substituting them into the basis expansion gives the predicted pattern on the original spatial locations.

\subsection{Comparing predictions of the same future state}

The prediction target consists of all $d$ future scores for every candidate. For example, with $d=40$ and $K=10$, the first 10 predicted means depend on the current scores and the other 30 are zero in centered coordinates. All 40 observed future scores contribute to the loss. This common target lets us assess whether modeling additional scores improves prediction.

We use a Gaussian working density to assess the predicted mean and the spread around it. Let $\boldsymbol{b}$ and $\boldsymbol{b}^+$ denote the current and future score vectors in the common $d$ coordinates. The predictive density is
\[
\widehat q_{i,K}(\boldsymbol{b}^+\mid\boldsymbol{b})
=
\varphi_d\bigl(\boldsymbol{b}^+;\widehat B_{i,K}\boldsymbol{b},\widehat\Sigma_{i,K}\bigr),
\]
where $\varphi_d(\,\cdot\,;\boldsymbol{\mu},\Sigma)$ is the $d$-variate Gaussian density with mean $\boldsymbol{\mu}$ and covariance $\Sigma$. We use a single residual covariance for each subject and candidate across time pairs. Up to an additive constant, minus twice the log density is
\[
\log\det\Sigma+
(\boldsymbol{b}^+-\boldsymbol{\mu})\transpose
\Sigma^{-1}(\boldsymbol{b}^+-\boldsymbol{\mu}).
\]
The quadratic term scales the prediction error by the forecast covariance, and the log determinant penalizes excessive spread. For a given current state, the expected loss depends on the distribution of future scores through its first two conditional moments. With unrestricted mean and covariance, finite second moments, and a positive definite conditional covariance, the conditional mean and covariance minimize the expected loss, including for non-Gaussian outcomes \citep[Section~4.4]{gneiting2007}.

To estimate the covariance, form the training residuals in all $d$ coordinates
\[
\widehat{\boldsymbol{e}}_{ijr}
=
\widehat{\boldsymbol{b}}_{ij}(u_r+\Delta)-
\widehat B_{i,K}\widehat{\boldsymbol{b}}_{ij}(u_r).
\]
To limit the number of covariance parameters, we partition the coordinates into blocks $I_b$, using the sorted elements of $\mathcal K\cup\{d\}$ as block endpoints. For $\mathcal K=\{2,4\}$ and $d=5$, the blocks are $\{1,2\}$, $\{3,4\}$ and $\{5\}$. Each candidate retains whole blocks, and all candidates use the same partition. We estimate the residual second moment within each block and set covariances between blocks to zero. The operation $\mathcal F_{v_{\min}}$ raises eigenvalues below $v_{\min}>0$ to $v_{\min}$, ensuring a positive definite covariance. The estimator is
\begin{equation}\label{eq:cov}
\widehat\Sigma_{i,K}
=
\operatorname{blockdiag}_{b}
\left\{
\mathcal F_{v_{\min}}
\left(
\frac{1}{n_i}\sum_{j=1}^{n_i}\sum_{r=1}^{R}\omega_r
(\widehat{\boldsymbol{e}}_{ijr})_{I_b}
(\widehat{\boldsymbol{e}}_{ijr})_{I_b}\transpose
\right)
\right\}.
\end{equation}
The denominator is $n_i$ because the pair weights sum to one within each trial. If $\mathcal K=\{1,\ldots,d\}$, each block has one coordinate and the covariance is diagonal. Equations~\eqref{eq:fit} and \eqref{eq:cov} give the Gaussian working fit in the estimated coordinates.

The time pairs provide the errors for fitting and scoring, and the complete trial is the sampling unit. We next use the trial losses to estimate how well each candidate predicts an independent new trial.

\section{An information criterion for dimension selection}

The choice of $K$ is based on prediction loss on a new trial from an observed subject. For each time pair in that trial, we use the current state to predict the future state and score the prediction at the observed future state. The loss $\ell_{i,K}(Z;\widehat{\boldsymbol z})$ on a trial $Z$ for subject $i$ is minus twice the fitted Gaussian log density, averaged over its time pairs with weights $\omega_r$. Here $\widehat{\boldsymbol z}$ collects the training moments used to estimate the common representation and the prediction model. All candidates are evaluated in the same $d$ coordinates.

Let $Z_{ij}$ denote training trial $j$ of subject $i$, and let $Z_i^\circ$ be a new trial drawn independently from the same trial distribution as subject $i$'s training trials. The expected loss over $Z_i^\circ$, with the training trials held fixed, describes the performance of the fit at hand. We define the risk by also averaging over draws of the training trials. With subject evaluation weights $\pi_i>0$ satisfying $\sum_i\pi_i=1$, the target is
\begin{equation}
R_{\log}(K)=\sum_i\pi_i\E\{\ell_{i,K}(Z_i^\circ;\widehat{\boldsymbol z})\}.
\end{equation}
For example, $\pi_i=1/N$ gives each subject equal weight in the risk regardless of the number of training trials.

A natural starting point is the average loss on the training data. For subject $i$ this is $\overline\ell_{i,K}=n_i^{-1}\sum_j\ell_{i,K}(Z_{ij};\widehat{\boldsymbol z})$. A training trial contributes to the mean and basis used to express its own states and to the transition and covariance used to score its own predictions. Those fitted quantities are independent of a new trial. This difference is the reason to correct the training loss. Following the generalized information criterion of \citet{konishi} and its use in functional regression by \citet[Section~6.1]{araki}, we estimate the expected gap
\[
R_{\log}(K)-\E\left\{\sum_i\pi_i\overline\ell_{i,K}\right\}
\]
and add it to the observed training loss. A positive gap means that training loss is smaller than new-trial loss on average.

The unit of replication is a complete trial. Its time pairs can be dependent, so we keep their contributions together when measuring what changes across trials. The fit uses averages of first and second moments. Once the fit is held fixed, the Gaussian score is quadratic in the current and future states and also depends on the trial through such moments. We can therefore use a single summary for both roles of a training trial. Write
\begin{equation}\label{eq:moments}
\boldsymbol{\tau}_{ij}=\bigl(\boldsymbol{m}^0_{ij},\boldsymbol{m}^-_{ij},\boldsymbol{m}^+_{ij},\operatorname{vech}R^0_{ij},
\operatorname{vech}D^0_{ij},\operatorname{vech}J^0_{ij},\operatorname{vec}F^0_{ij}\bigr)\transpose .
\end{equation}
These are moments of the spatially transformed observations $\boldsymbol{y}_{ij}(t)$ before centering. For example, $\boldsymbol m^-_{ij}=\sum_r\omega_r\boldsymbol y_{ij}(u_r)$ is the mean current state in a trial. The pair $(\boldsymbol{m}^0,R^0)$ contains the mean and second moment over observation times with weights $\kappa_s$. The pairs $(\boldsymbol{m}^-,D^0)$ and $(\boldsymbol{m}^+,J^0)$ contain the corresponding moments over the current and future states of the time pairs, with weights $\omega_r$. The matrix $F^0$ is the weighted mean of the outer products of future states with current states. The operator $\operatorname{vech}$ stacks the lower triangle of a symmetric matrix, including the diagonal, and $\operatorname{vec}$ stacks all columns.

Let $\widehat{\boldsymbol{z}}_i=n_i^{-1}\sum_j\boldsymbol{\tau}_{ij}$ be the average of these summaries for subject $i$. Write $\boldsymbol{z}_i=\E\boldsymbol{\tau}_{ij}$ and $\Omega_i=\operatorname{Cov}(\boldsymbol{\tau}_{ij})$ for the corresponding mean and covariance across trials. Stacking the subject means gives $\widehat{\boldsymbol{z}}$ and $\boldsymbol{z}$.

For a fixed fit, the loss on an evaluation trial $Z$ takes the form $\alpha_{i,K}(\widehat{\boldsymbol{z}})+\boldsymbol{c}_{i,K}(\widehat{\boldsymbol{z}})\transpose\boldsymbol{\tau}_i(Z)$, where $\boldsymbol{\tau}_i(Z)$ is the summary of that trial. Thus $\boldsymbol{c}_{i,K}$ gives the weight with which each moment enters the score. Averaging this loss over training trials substitutes $\widehat{\boldsymbol{z}}_i$ for $\boldsymbol{\tau}_i(Z)$. Averaging over the new trial, conditional on the same fit, substitutes $\boldsymbol{z}_i$. The constant term cancels, giving the exact identity
\begin{equation}\label{eq:identity}
\E\{\ell_{i,K}(Z_i^\circ;\widehat{\boldsymbol{z}})\mid\text{training trials}\}-\overline\ell_{i,K}
=-\boldsymbol{c}_{i,K}(\widehat{\boldsymbol{z}})\transpose(\widehat{\boldsymbol{z}}_i-\boldsymbol{z}_i).
\end{equation}

The moment deviation on the right has mean zero. Its product with the fitted coefficient can have a nonzero mean because both depend on the same trials. To find the leading term, expand $\boldsymbol{c}_{i,K}(\widehat{\boldsymbol{z}})$ around $\boldsymbol{z}$. A change in another subject's moments can change the coefficients through the common basis. Its contribution to the leading expectation vanishes because raw moment deviations from different subjects are independent. The covariance of subject $i$'s mean is $\Omega_i/n_i$, so the leading contribution for that subject is $-\tr\{\partial_i\boldsymbol{c}_{i,K}(\boldsymbol{z})\Omega_i\}/n_i$. The derivative $\partial_i$ measures how changing subject $i$'s training moments shifts the coefficients of the score. The trace is the expected inner product of a trial's centered moments and the corresponding linear change in the score coefficients.

We estimate $\Omega_i$ by $\widehat\Omega_i=n_i^{-1}\sum_j(\boldsymbol{\tau}_{ij}-\widehat{\boldsymbol{z}}_i)(\boldsymbol{\tau}_{ij}-\widehat{\boldsymbol{z}}_i)\transpose$ and evaluate the derivative at the fitted moments. The resulting criterion is
\begin{equation}\label{eq:ic}
\begin{aligned}
\operatorname{IC}(K)&=\sum_i\pi_i\left(\overline\ell_{i,K}+\frac{\widehat\gamma_{i,K}}{n_i}\right),\\
\widehat\gamma_{i,K}&=\mathcal C_n\left[-\tr\{\partial_i\boldsymbol{c}_{i,K}(\widehat{\boldsymbol{z}})\widehat\Omega_i\}\right].
\end{aligned}
\end{equation}
Here $n=\sum_i n_i$ and $\mathcal C_n$ clips its argument to $[-n,n]$. An undefined derivative contributes zero. We select the smallest dimension attaining the minimum of $\operatorname{IC}(K)$ over $\mathcal K$. To compute the trace, we differentiate each trial loss in the training direction $\boldsymbol{\tau}_{ij}-\widehat{\boldsymbol{z}}_i$, holding the raw evaluation trial fixed. The centered directions sum to zero and cancel the derivative of the constant term $\alpha_{i,K}$ when averaged. The remaining average is the trace in \eqref{eq:ic}, before taking its negative.

A perturbation to subject $i$'s training moments affects the fitted score in two ways. It changes that subject's transition and covariance in the current coordinates. It also changes the common coordinates, in which the fit and the evaluation are both performed. Full uses both changes in \eqref{eq:ic}. Frozen isolates the first by holding the fitted mean and basis fixed only during differentiation. At any given $K$, both criteria begin with the same fit and training loss.

To express this decomposition, let $g(\boldsymbol{z})$ collect the common mean and basis, and write $\boldsymbol{c}_{i,K}(\boldsymbol{z})=\boldsymbol{h}_{i,K}(\boldsymbol{z}_i,g(\boldsymbol{z}))$. For a perturbation $\boldsymbol{v}$ of subject $i$'s moment block, the chain rule gives
\[
\partial_i\boldsymbol{c}_{i,K}(\boldsymbol{z})[\boldsymbol{v}]
=
D_1\boldsymbol{h}_{i,K}(\boldsymbol{z}_i,g(\boldsymbol{z}))[\boldsymbol{v}]
+
D_2\boldsymbol{h}_{i,K}(\boldsymbol{z}_i,g(\boldsymbol{z}))
[\partial_i g(\boldsymbol{z})[\boldsymbol{v}]] .
\]
The first term is the derivative used by Frozen. The second accounts for changes to the scores of even a fixed observed state $\boldsymbol{y}$. If the common mean and basis change by $\delta\boldsymbol{m}$ and $\delta Q_d$, its score changes to first order by
\[
(\delta Q_d)\transpose(\boldsymbol{y}-\boldsymbol{m})-Q_d\transpose\delta\boldsymbol{m}.
\]
The change affects current and future scores, and hence the transition, covariance and loss evaluated in these coordinates. Section~4 quantifies the bias from omitting this term.

\section{Calibration of expected prediction risk}

The correction in \eqref{eq:ic} is intended to remove the term of order $n^{-1}$ in the bias of the training loss. We first establish this property for Full, then determine how much of that bias remains when the common representation is held fixed. Both results concern the risk $R_{\log}(K)$ for each candidate.

We let the number of training trials grow for the same subjects. The number of subjects $N$, spatial dimension $p$, response dimension $d$, candidate set $\mathcal K$, observation design, prediction horizon $\Delta$, and weights are fixed. With $n=\sum_i n_i$, we let $n_i/n$ converge to a positive constant for each subject. Complete trials are independent across subjects and trials, with a common distribution across trials of a given subject. Observations within a trial may be dependent. We assume finite fourth moments of the maximum weighted-state norm within a trial and finite eighth moments of the trial-moment vectors $\boldsymbol{\tau}_{ij}$. These conditions control fluctuations of the empirical moments.

At the population moments, the predictor moment matrices are positive definite for every $K\in\mathcal K\cup\{d\}$. A positive eigenvalue gap at each boundary $K<p$ in $\mathcal K\cup\{d\}$ separates the corresponding spatial subspaces. Eigenvalues within a covariance block may be tied because the loss is invariant to rotations within that block. For each $K\in\mathcal K\cup\{d\}$, the population residual covariance in each block has all its eigenvalues strictly above the floor. This makes the floor inactive in a neighborhood of the population fit.

On that neighborhood, the intercept and coefficient maps $\alpha_{i,K}$ and $\boldsymbol c_{i,K}$ have bounded continuous derivatives through order three. The fitted quantities exist almost surely for all sufficiently large trial counts, and the fitted intercepts and coefficients have uniformly bounded fourth moments over those counts and $K\in\mathcal K\cup\{d\}$. The local conditions allow a Taylor expansion of the loss coefficients. The uniform moment bound controls the contribution to expected loss from fits outside that neighborhood.

\begin{theorem}\label{thm:calibration}
Under these conditions,
\[
\max_{K\in\mathcal K}\left|\E\{\operatorname{IC}(K)\}-R_{\log}(K)\right|=o(n^{-1}).
\]
The estimated coefficient $\widehat\gamma_{i,K}$ converges in mean to $-\tr\{\partial_i \boldsymbol{c}_{i,K}(\boldsymbol{z})\Omega_i\}$.
\end{theorem}

Averaging over repeated training samples, the corrected criterion estimates the risk of each candidate with bias smaller than order $n^{-1}$. The bound holds simultaneously over the fixed candidate set.

\subsection{Bias remaining after freezing the representation}

For Full and Frozen, the fitted predictors and the training losses agree for each $K$. Their corrections differ through the derivative of the fitted common mean and basis. Denote that contribution to the leading correction for subject $i$ by
\begin{equation}\label{eq:rep-trace}
b^{\mathrm{rep}}_{i,K}
=-\tr\!\left[
\{D_2\boldsymbol{h}_{i,K}(\boldsymbol{z}_i,g(\boldsymbol{z}))\,\partial_i g(\boldsymbol{z})\}\,\Omega_i
\right].
\end{equation}
This term measures how changes in subject $i$'s trial moments affect the loss through the estimated coordinates, weighted by the covariance of those moments. The term is zero when the representation is known.

\begin{proposition}[First-order bias of the Frozen criterion]\label{prop:frozen}
Under the conditions of Theorem~\ref{thm:calibration}, assume also that the fixed-representation loss coefficient and intercept maps are three times continuously differentiable locally. Uniformly over the finite candidate set,
\begin{align}
 \E\{\operatorname{IC}_{\rm Frozen}(K)\}-R_{\log}(K)
 &= -\sum_i\frac{\pi_i}{n_i}b^{\rm rep}_{i,K}+o(n^{-1}),\label{eq:frozen-bias}\\
 \E\{\operatorname{IC}_{\rm Full}(K)-\operatorname{IC}_{\rm Frozen}(K)\}
 &= \sum_i\frac{\pi_i}{n_i}b^{\rm rep}_{i,K}+o(n^{-1}).\label{eq:ic-diff}
\end{align}
\end{proposition}

If the weighted sum in \eqref{eq:ic-diff} is positive, Frozen understates the candidate's risk to first order. If the sum is negative, Frozen overstates it. For dimension selection, what matters is how that contribution changes with $K$.

\subsection{A two-dimensional example}

Can estimating a common basis affect the risk estimates differently for two candidate dimensions? Consider one subject with one input--output pair per independent trial, $p=d=2$, and $W=I_2$. We take the mean to be known and equal to zero, so that only estimation of the basis contributes to \eqref{eq:rep-trace}. We estimate the basis from the input vectors. Let $\boldsymbol X$ denote the current state and $\boldsymbol Y$ the future state, with
\[
 \boldsymbol{X}\sim N_2\{\boldsymbol{0},\operatorname{diag}(\lambda_1,\lambda_2)\},\qquad
 \boldsymbol{Y}=\operatorname{diag}(a_1,a_2)\boldsymbol{X}+\boldsymbol{\epsilon} .
\]
Here $\lambda_1>\lambda_2>0$, $|a_k|<1$, and the Gaussian noise is independent of $\boldsymbol X$ and has diagonal covariance with entries $\lambda_k(1-a_k^2)$. The two states therefore have the same marginal covariance. We compare transitions with $K=1$ and $K=2$ in the same two-dimensional response space. Both candidates use a diagonal working covariance and a floor below the population residual variances.

\begin{proposition}[The omitted correction can vary with dimension]\label{prop:basis-example}
In this example, dropping the subject index,
\[
 b^{\rm rep}_{1}=\frac{2a_1a_2\lambda_1}{\lambda_1-\lambda_2},
 \qquad b^{\rm rep}_{2}=0 .
\]
For $(\lambda_1,\lambda_2)=(2,1)$ and $a_1=a_2=1/2$, Frozen has leading bias $-1/n$ at $K=1$ and zero leading bias at $K=2$. Changing $a_2$ to $-1/2$ reverses the sign at $K=1$.
\end{proposition}

With a fixed positive eigengap, the example shows how estimating the same basis for both fits can shift the two risk estimates by different amounts.

Selection depends on differences between estimated risks. Let $\Delta_K=\operatorname{IC}_{\rm Full}(K)-\operatorname{IC}_{\rm Frozen}(K)$. For dimensions $K$ and $L$, Full adds $\Delta_K-\Delta_L$ to the gap between the Frozen scores. A strict ordering can reverse only if this change opposes the original gap and is larger in magnitude. A more accurate risk estimate at a given $K$ can therefore leave the selected dimension unchanged. Section~5 examines both the calibration of risk estimates and the loss incurred after choosing a dimension.

\FloatBarrier
\section{Simulation studies}
The simulations use $p=64$ locations, a cosine basis and a working dimension of $d=12$. All twelve candidate fits use the same estimated response basis. The 32 main settings cover core autoregressive designs, eigengap variations, robustness checks, and matched trial-length designs. Two robustness settings use standardized $t_{20}$ innovations. The other main settings and the 18 boundary settings use Gaussian innovations. Each setting has 1,000 replications. We compare Full and Frozen with an AIC reference that treats pairs as independent, five-fold trial cross-validation (CV), and 90\% and 95\% variance-explained rules. CV refits the representation and transitions in each training fold.

For each fitted candidate, the generator supplies the exact conditional test loss. We measure calibration bias by the average difference between the criterion and this conditional test loss. We measure regret by the loss of the selected candidate minus the smallest conditional loss among all fitted candidates in the same replication.

Table~\ref{tab:sim-main} separates calibration at a specified dimension from the consequences of choosing a dimension. In Panel A, the dimension is fixed at $K=10$ for every method and replication. This comparison holds the predictive fit fixed and tests how well each criterion estimates its loss. In Panel B, each criterion selects its own dimension from the same set of fitted candidates. The regret difference is paired within each replication, so the same minimum candidate loss is subtracted from both selected losses.

\begin{table}[tbp]
\centering
\caption{Effect of accounting for the estimated representation in three simulation settings. Each column uses 1,000 paired replications with 32 predictor--response pairs per trial. Parentheses give Monte Carlo standard errors on the displayed scale. A negative change in regret favours Full.}
\label{tab:sim-main}
\begin{tabular}{lrrr}
\toprule
 & Hidden dynamics & Boundary A & Boundary B\\
Subjects, trials per subject & $(8,100)$ & $(4,25)$ & $(4,100)$\\
\midrule
\multicolumn{4}{l}{A. Signed calibration bias at $K=10$ ($\times10^3$)}\\
Frozen & $-4.10$ (0.98) & $-49.67$ (2.87) & $-8.92$ (1.39)\\
Full & $-0.16$ (0.98) & $-19.84$ (2.87) & $-1.62$ (1.39)\\
\midrule
\multicolumn{4}{l}{B. Dimension selection and subsequent prediction}\\
Mean selected $K$, Frozen & 10.001 & 8.371 & 9.298\\
Mean selected $K$, Full & 10.001 & 8.477 & 9.486\\
Different selected $K$ (\%) & 0.0 & 4.7 & 9.4\\
Change in regret ($\times10^3$) & 0.000 (0.000) & $+0.971$ (0.178) & $-0.129$ (0.019)\\
\bottomrule
\end{tabular}
\end{table}

Table~\ref{tab:sim-overview} summarizes the 50 main and boundary settings. At $K=10$, the median absolute calibration bias was smaller for Full than for Frozen or nominal AIC in both groups. Comparing Full with Frozen at every candidate $K$, Full gave a smaller absolute mean bias in all 384 main and 216 boundary setting-by-dimension comparisons. The comparison of selected fits gives a different picture. Full had lower mean regret than either variance rule in all 50 settings. Relative to Frozen and trial CV, its mean regret could be lower, equal or higher. The comparisons across settings are descriptive.

\begin{table}[tbp]
\centering\small
\caption{Calibration and selection across the full main and boundary designs. Panel A shows the median, across settings, of absolute mean calibration bias at $K=10$, multiplied by $10^3$. Panel B counts settings in which Full had lower, equal or higher mean conditional regret than each comparator, using 1,000 paired replications per setting. Differences of magnitude at most $10^{-12}$ are counted as ties.}
\label{tab:sim-overview}
\begin{tabular}{lrrrrrr}
\toprule
 & \multicolumn{3}{c}{Main (32 settings)} & \multicolumn{3}{c}{Boundary (18 settings)}\\
\midrule
\multicolumn{7}{l}{A. Median absolute calibration bias at $K=10$ ($\times10^3$)}\\
Full & \multicolumn{3}{c}{3.262} & \multicolumn{3}{c}{9.365}\\
Frozen & \multicolumn{3}{c}{9.431} & \multicolumn{3}{c}{27.691}\\
Nominal AIC & \multicolumn{3}{c}{8.335} & \multicolumn{3}{c}{21.262}\\
\midrule
\multicolumn{7}{l}{B. Mean conditional regret after selection (number of settings)}\\
Comparator & Lower & Equal & Higher & Lower & Equal & Higher\\
Frozen & 1 & 22 & 9 & 2 & 3 & 13\\
Trial CV & 7 & 12 & 13 & 8 & 3 & 7\\
Nominal AIC & 3 & 16 & 13 & 2 & 3 & 13\\
90\% variance & 32 & 0 & 0 & 18 & 0 & 0\\
95\% variance & 32 & 0 & 0 & 18 & 0 & 0\\
\bottomrule
\end{tabular}
\end{table}

\begin{figure}[tbp]
\centering
\includegraphics[width=\linewidth]{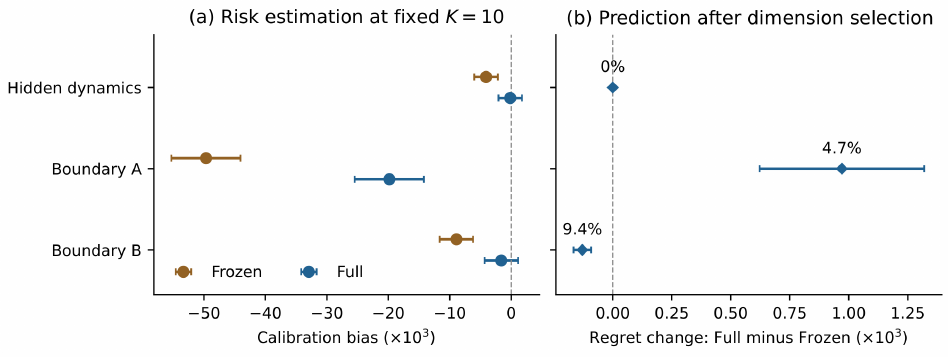}
\caption{Fixed-dimension calibration and prediction after selection. Calibration bias is criterion minus exact conditional test loss. A negative regret difference favours Full. Percentages give the frequency of different selected dimensions. Bars give $\pm1.96$ Monte Carlo standard errors. The boundary examples show the largest increase and decrease in mean regret among the 18 settings.}
\label{fig:simulation}
\end{figure}

The hidden-dynamics example illustrates why the two questions should be separated (Figure~\ref{fig:simulation}). The tenth coordinate has modest marginal variance but carries temporal dependence. The 90\% and 95\% variance rules selected $6$ and $9$ coordinates, respectively, whereas Full and Frozen both averaged $10.001$. The two variance rules had mean regrets of $1.649$ and $0.828$, respectively. Both information criteria had mean regret below $0.00001$. At $K=10$, Full moved the signed calibration bias from $-0.00410$ to $-0.00016$. Nevertheless, Full and Frozen selected the same dimension in each of the 1,000 replications. In this setting, accounting for the estimated representation improved the estimate of the loss at $K=10$ without changing the dimension ultimately used for prediction.

The two boundary examples are the settings with the largest increase and decrease in mean regret among the 18 settings examined, not representative averages. In both, Full reduced the absolute calibration bias at $K=10$, but it changed the selected dimension in some replications (4.7\% and 9.4\%). Mean regret increased by $0.971\times10^{-3}$ in Boundary A and decreased by $0.129\times10^{-3}$ in Boundary B. Full selected a somewhat higher dimension on average in both settings. In the comparison between $K=8$ and $K=10$, the average conditional loss favoured $K=8$ in Boundary A but $K=10$ in Boundary B, with a smaller difference. These contrasts help explain why a shift toward higher dimensions need not have the same effect on prediction in the two settings; the regrets account for all twelve candidates.

\begin{figure}[tbp]
\centering
\includegraphics[width=.97\linewidth]{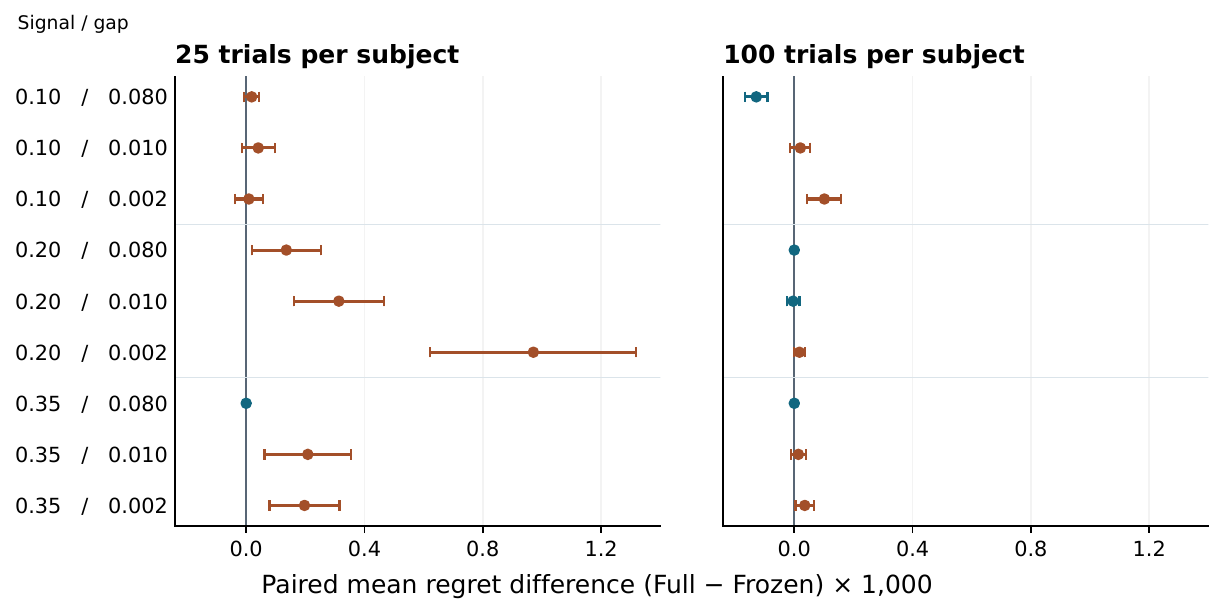}
\caption{Paired differences in regret after dimension selection across all 18 boundary settings. Row labels give the tenth-coordinate signal coefficient and the eigengap between the tenth and eleventh coordinates. Negative differences favour Full. Bars show $\pm1.96$ paired Monte Carlo standard errors over 1,000 replications per setting.}
\label{fig:boundary-all}
\end{figure}

Figure~\ref{fig:boundary-all} places the two extreme examples in the context of the full set of 18 boundary settings. Differences are paired across fits on the same simulated trials. Full gave neither uniform improvement nor deterioration, and the largest increase occurred with 25 trials per subject.

In a separate check with 10 trials per subject and eight pairs per trial, mean regret over 100 replications was $0.247$ for Full and $0.038$ for trial CV. The analytic correction was not a substitute for trial CV in that sparse design.

\subsection{Independent trials versus within-trial pairs}
Table~\ref{tab:matched} compares two AR(2) designs with the same number of lagged pairs per subject. The same marginal and one-lag covariances are used in the corresponding AR(1) and AR(2) designs; the AR(2) construction changes longer-lag dependence. In the two matched AR(2) designs, replacing independent trials by more pairs per trial did not preserve calibration. Frozen already uses trial-level derivatives, so its difference from nominal AIC is not an effect of estimating the representation.

\begin{table}[tbp]
\centering
\caption{Calibration bias at $K=10$ in two AR(2) designs, with 3,200 lagged pairs per subject in each. Entries are criterion minus exact conditional test loss, with Monte Carlo standard errors in parentheses, from 1,000 replications per setting and eight subjects.}
\label{tab:matched}
\small
\begin{tabular}{lrrrr}
\toprule
Trials/subject & Pairs/trial & Full & Frozen & Nominal AIC\\
\midrule
100 & 32  & $0.00065$ (0.00106) & $-0.00599$ (0.00106) & $-0.03742$ (0.00105)\\
 25 & 128 & $-0.00636$ (0.00114) & $-0.01317$ (0.00114) & $-0.04363$ (0.00113)\\
\bottomrule
\end{tabular}
\end{table}

\subsection{Estimating a difference between two candidate risks}
A small population eigenvalue gap does not imply that fitted models with two different dimensions have similar predictive risks. To separate these issues, we first extended the Gaussian boundary design to 5, 10 and 25 trials per subject, crossing each count with the original three coefficients for the tenth coordinate and three eigengaps between coordinates 10 and 11. This gave 27 settings, with 1,000 replications each. We used four subjects and 32 lagged pairs per trial throughout.

We then constructed four settings in which the mean loss difference between $K=10$ and $K=8$ would be relatively small. In a separate calibration run, for each of 5 and 10 trials per subject and eigengaps $0.080$ and $0.010$, we chose the tenth-coordinate coefficient that brought the mean exact conditional loss difference closest to zero. Neither Full nor Frozen was used to choose these coefficients. We evaluated the four resulting settings on 1,500 fresh training replications each. In both experiments we computed the exact conditional risk for every fitted candidate from the generator moments, and separately scored 32 independent test trials per subject. The test batches were shared by all candidates and were not used for estimating the basis, fitting the transitions or choosing a dimension.

The pairwise target is the exact conditional loss at $K=10$ minus that at $K=8$, given the training fit. The error for a criterion is its corresponding estimated difference minus this target. We report both the mean error (bias) and mean absolute error (MAE). Selection still ranges over all 12 candidates. Any difference in their selected conditional losses equals the paired difference in regret because the same conditional minimum is subtracted from both losses.

In the 27-setting grid, Full had smaller absolute bias at the fixed dimension $K=10$, but larger MAE for the $10$ versus $8$ risk difference in every setting. At five trials per subject, for example, averaging the nine settings equally gives fixed-$K$ biases of $-0.619$ for Frozen and $-0.502$ for Full, yet the gap MAEs were $0.157$ and $0.165$, respectively. The mean selected exact loss under Full was higher in 25 settings, lower in one, and unchanged in one. The independently simulated test losses gave the same directions for these changes.

The confirmation in Table~\ref{tab:sim-tight} gives the same distinction when the average gap is narrow. In setting C1 the mean exact difference was $-0.0030$. The average corrections added by Full relative to Frozen were $0.132$ at $K=8$ and $0.114$ at $K=10$. Both additions reduced the absolute bias at their respective dimensions. Their difference, however, shifted the estimated gap further below its target. In all four settings, Full increased the MAE of the risk difference and produced slightly higher mean loss after selection, both under the exact calculation and on the independently simulated trials. An exploratory check restricted to replications with an actual conditional gap smaller than $0.01$ in absolute value showed no consistent advantage for Full; the restriction uses oracle information and is not a procedure for choosing a dimension.

\begin{table}[!htbp]
\centering\small
\caption{Independent confirmation in the four settings calibrated to narrow the average $K=10$ versus $K=8$ risk gap. Loss quantities are multiplied by $10^3$. Changes are Full minus Frozen; a negative change in MAE or selected loss favours Full. Parentheses are Monte Carlo standard errors.}
\label{tab:sim-tight}
\begin{tabular}{lrrrr}
\toprule
 & C1 & C2 & C3 & C4\\
Trials per subject & 5 & 5 & 10 & 10\\
Population eigengap & 0.080 & 0.010 & 0.080 & 0.010\\
Conditional loss difference, $10-8$ & -3.0 (1.6) & 21.1 (5.6) & 22.2 (0.6) & -12.0 (2.2)\\
Gap bias, Frozen & -159.0 (2.2) & -168.1 (2.1) & -35.3 (0.9) & -38.2 (0.9)\\
Gap bias, Full & -176.7 (2.2) & -168.9 (2.3) & -42.6 (0.9) & -40.0 (1.0)\\
Change in gap MAE & +16.8 (0.2) & +3.0 (0.7) & +5.3 (0.1) & +2.3 (0.2)\\
Different selected $K$ (\%) & 2.5 & 5.6 & 10.3 & 4.3\\
Change in exact selected loss & +3.4 (0.6) & +7.9 (1.0) & +2.3 (0.2) & +1.2 (0.2)\\
Change in simulated test loss & +3.3 (0.6) & +7.9 (1.0) & +2.2 (0.3) & +1.0 (0.3)\\
\bottomrule
\end{tabular}
\end{table}

\FloatBarrier
\section{Application to motor-task EEG}\label{sec:eeg}
We analyse the PhysioNet EEG Motor Movement/Imagery Dataset \citep{pollard,schalk,schalkbci}, using trials cued for actual left-fist movement (event T1 in runs 3, 7 and 11). The analysis uses 33 states from cue onset through 1.6 s at 50-ms intervals. Each state consists of 64 scalp voltages. The continuous EEG recordings were band-pass filtered in both directions
using a Butterworth filter with nominal cutoffs at 1 and 40~Hz. The
signals were then common-average referenced and baseline corrected within
each epoch. For both analyses, we retained the same 83 participants, each
with at least 12 eligible trials under each of the two trial inclusion
rules. The main analysis included 1,891 trials. The amplitude-restricted
analysis excluded trials for which the largest channel-wise peak-to-peak
amplitude over the full epoch, from 0.5~s before to 1.6~s after the cue,
exceeded 500~$\mu$V. This left 1,712 trials.

\subsection{Prediction on held-out trials}
We use a common response dimension $d=40$ and compare $K=1,\ldots,40$. In each outer split, we withheld about 20\% of complete trials within participant and recording run, giving 387 held-out trials in the all-eligible analysis and 342 after amplitude restriction. The pooling and evaluation weights were equal across participants. We used a diagonal residual covariance with floor $10^{-6}$ in squared microvolts. The variance rules use total spatial variance, and trial CV refits the entire model within each of five inner folds.

We evaluated three baselines on the same held-out trials in the same 40-dimensional response space. The cue-time mean predicts the future state by averaging, at its target time relative to cue onset, the states in that participant's training trials. Its predictive mean depends on the participant and target time. The pooled-mean baseline uses the training pooled mean, and persistence uses the current state. For each baseline, the participant-specific diagonal residual variances were estimated using the outer training trials.

\begin{figure}[tbp]
\centering
\includegraphics[width=.96\linewidth]{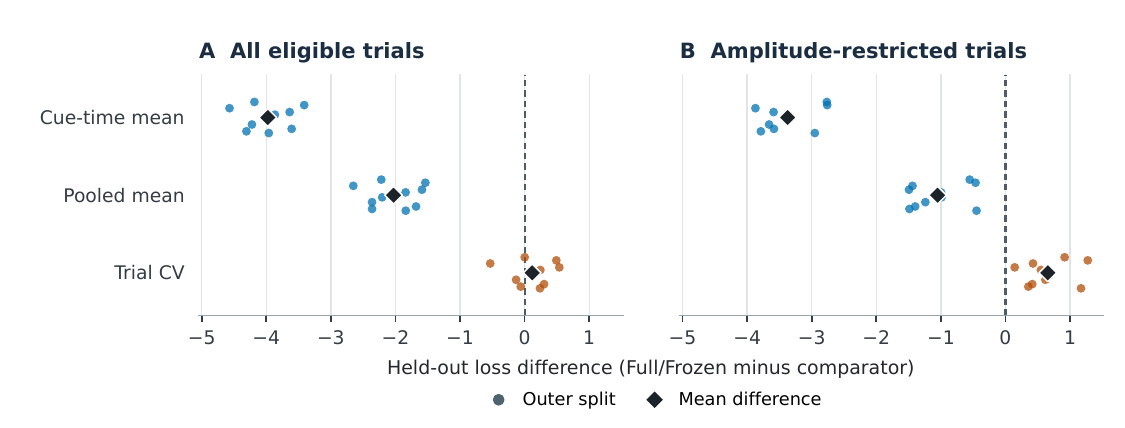}
\caption{Paired differences in held-out EEG prediction loss on the same outer test partitions. Each dot is one split and each diamond is the mean difference. Negative values favour the common fit selected by Full and Frozen. The vertical line marks equality. The plotted differences are descriptive because the outer held-out sets overlap.}
\label{fig:eeg-paired}
\end{figure}

Table~\ref{tab:eeg} reports averages over ten overlapping outer splits per trial inclusion rule. Figure~\ref{fig:eeg-paired} shows differences on the same held-out trials. The 40-coordinate dynamic fit had lower loss than the cue-time mean in all ten splits under each rule, with mean reductions of $3.977$ for all eligible trials and $3.372$ after amplitude restriction. It also had lower loss than the pooled mean, the strongest of the three baselines by mean loss, in every split. The corresponding reductions were $2.029$ and $1.051$. These comparisons show the predictive contribution of using the current EEG in this application. They concern new trials from participants represented in the training set and use retrospectively preprocessed states.

Both Full and Frozen selected $K=40$ in every split under both trial inclusion rules. Trial CV selected 23.5 coordinates on average with all eligible trials and 18 after amplitude restriction. The trial-CV results in Figure~\ref{fig:eeg-paired} show the effect of choosing a dimension within the same dynamic model family. Full/Frozen had higher loss than trial CV by $0.118$ on average for all eligible trials and by $0.655$ after amplitude restriction. Trial CV had lower loss in every restricted split. The 90\% variance rule gave the lowest average loss among the listed strategies after amplitude restriction.

\begin{table}[tbp]
\centering
\caption{Mean selected dimension and held-out loss for EEG prediction 50 ms ahead, averaged over ten overlapping outer splits. Smaller loss is preferred. Baselines with dashes do not select a dimension.}
\label{tab:eeg}
\begin{tabular}{lrrrr}
\toprule
&\multicolumn{2}{c}{All eligible trials}&\multicolumn{2}{c}{Amplitude restriction}\\
&$K$&Loss&$K$&Loss\\\midrule
Full / Frozen &40&297.574&40&295.159\\
Trial CV &23.5&297.456&18&294.504\\
90\% variance &21&297.601&23.8&294.377\\
95\% variance &34.8&297.517&38&294.977\\
\midrule
Cue-time mean &---&301.550&---&298.531\\
Pooled mean &---&299.603&---&296.210\\
Persistence &---&315.271&---&311.986\\
\bottomrule
\end{tabular}
\end{table}

\subsection{Criterion values and held-out loss across candidate dimensions}
\begin{figure}[tbp]
\centering
\includegraphics[width=\linewidth]{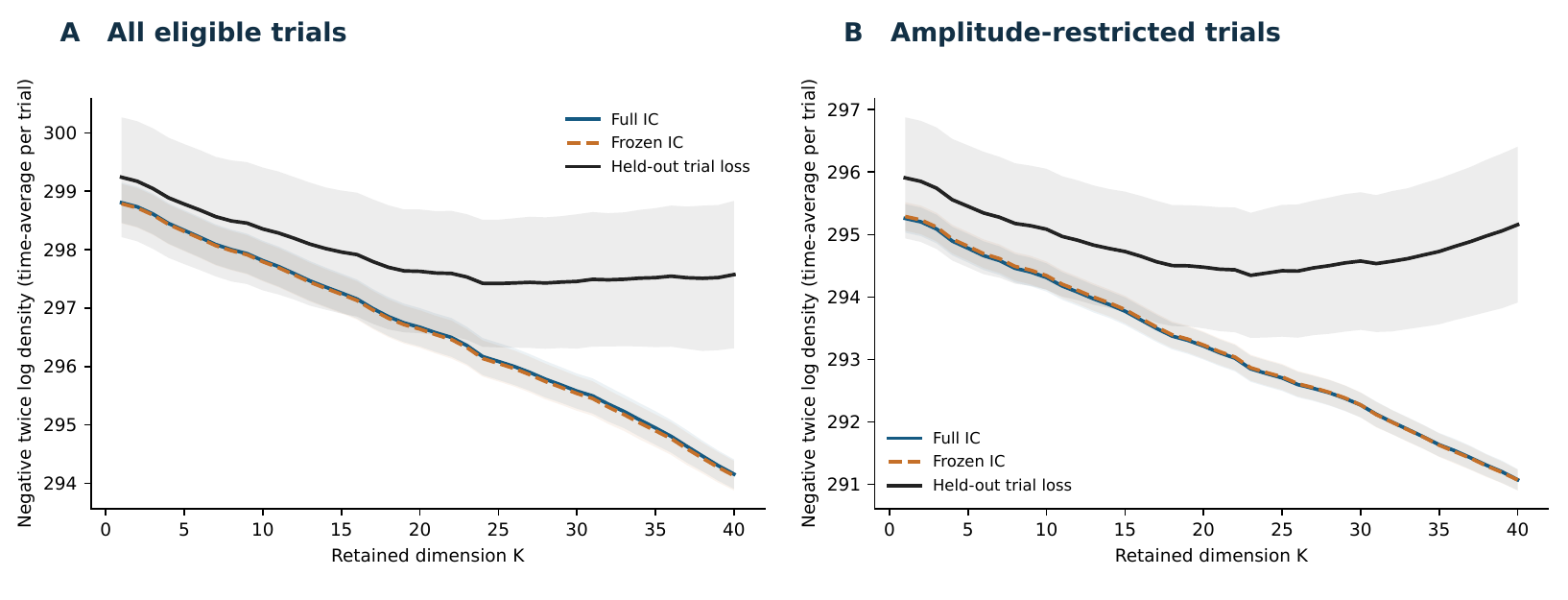}
\caption{Information criteria and held-out EEG loss across candidate dimensions, scored in the same 40-dimensional working response space. Lines average ten outer splits. Shading shows split-to-split standard deviations, not confidence bands; the test sets overlap. The two panels use different vertical scales.}
\label{fig:eeg-risk-curves}
\end{figure}

Figure~\ref{fig:eeg-risk-curves} shows the criterion and held-out curves across all candidate dimensions. In both samples, the mean Full and Frozen curves decrease through $K=40$. Mean held-out loss instead levels off by the mid-twenties for all eligible trials and rises again at higher dimensions after amplitude restriction. At each $K$ the two analytic criteria score the same fitted distribution: their separation is the additional common mean-and-basis correction. That separation is small relative to the decline in both criteria. This explains why adding the correction did not change the selected dimension here; it does not establish the cause of the discrepancy between the criterion and held-out curves.

\subsection{Descriptive comparison of participant responses}
The held-out comparison evaluates prediction accuracy. As a separate descriptive analysis, we use the fitted transitions to ask whether participants differ in how they propagate the same spatial input over 50 ms. In the EEG analysis the spatial weights are equal. Let $\boldsymbol{g}$ be the unit vector obtained by subtracting the spatial average from the indicator for Cz and scaling the resulting contrast to unit norm. With $\widehat Q_K=\widehat Q_d P_K\transpose$, the fitted change of the electrode pattern about its mean per unit input is
\[
\widehat{\boldsymbol{r}}_{i,K}(\boldsymbol{g})=\widehat Q_K\widehat A_{i,K}\widehat Q_K\transpose \boldsymbol{g} .
\]
The rightmost projection expresses the same electrode contrast in the fitted coordinates. The transition advances the retained scores by one 50-ms step, and the leftmost factor returns the result to electrode coordinates. This calculation describes how the fitted model propagates a specified scalp pattern.

\begin{figure}[tbp]
\centering
\includegraphics[width=.88\linewidth]{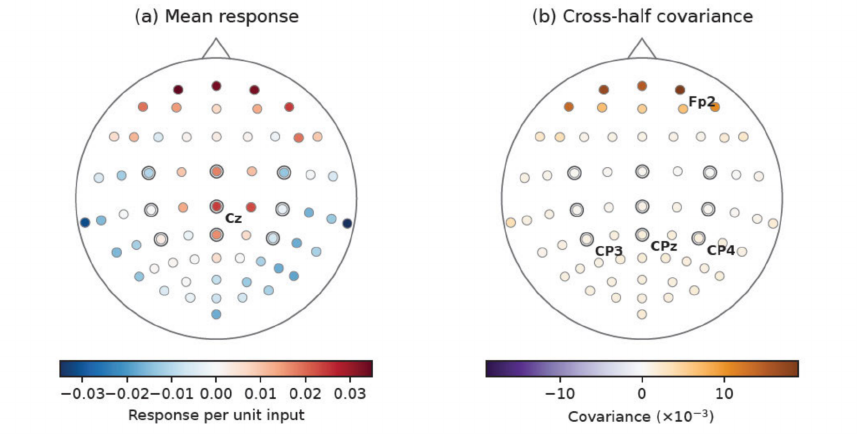}
\caption{Fitted 50-ms responses to a common Cz input at $K=40$. The panels show the mean response and the cross-half covariance averaged over ten trial splits. Double circles mark the nine electrodes examined in more detail.}
\label{fig:response}
\end{figure}

To assess whether participant differences persist across trials, we split complete trials into two nearly equal sets within participant and run. The pooled mean, common basis and individual transitions are estimated separately in the two halves. At each output electrode we subtract the corresponding half-specific across-participant mean and calculate the sample covariance of the two sets of deviations across participants. A positive covariance means that participants above the mean in one fit tend to be above the mean in the other. This summary can be large at a site with a small average response, because it describes variation among participants. The two panels of Figure~\ref{fig:response} show these quantities in the scalp orientation used for the observed EEG in the Introduction.

Among the nine central electrodes highlighted in Figure~\ref{fig:response}, the mean response is largest at Cz and the cross-half covariance is largest at CPz. Across all 64 electrodes, the maximum cross-half covariance is at frontopolar electrode Fp2 for $K=40$. At CPz, cross-half covariance is positive in all ten splits at both $K=20$ and $K=40$, with or without amplitude restriction. With all eligible trials, the average covariance at CPz was $1.677\times10^{-3}$ at $K=40$ and $0.425\times10^{-3}$ at $K=20$. The corresponding values after amplitude restriction were $1.636\times10^{-3}$ and $0.489\times10^{-3}$. Thus the direction of agreement at CPz persisted when the representation was truncated, while its magnitude depended on the retained dimension. For the Cz input, CP4 illustrates how the two summaries can differ at one electrode. Its mean fitted response was negative, while its participant deviations were positively associated across halves. These are descriptive results for the fitted scalp-level response. The splits overlap, and frontopolar patterns may include ocular or other non-neural contributions.

\FloatBarrier
\section{Discussion}
There are two distinct uses of an information criterion in this problem: estimating the predictive loss at a given truncation and choosing among truncations. The proposed correction accounts for estimating the common spatial representation and the subject-specific prediction model from the same trials. Its first-order justification applies to expected predictive loss at each candidate dimension. The simulations show why this qualification matters. When trials were scarce, adjusting for the common representation improved the bias of individual risk estimates but did not necessarily improve the comparison between them. Similar upward adjustments to two risk estimates largely cancel when the estimates are subtracted; a smaller remaining adjustment can still move the estimated difference away from its target, as in Table~\ref{tab:sim-tight}. The comparison between Full and Frozen isolates this effect without changing the predictive fit at a given dimension. The new results concern a particular pairwise contrast and Gaussian designs, not a general ordering of the selectors. They make a case for reporting risk differences and independent-trial loss separately from fixed-dimension bias.

The EEG example illustrates both the usefulness and the limits of the approach. The common spatial basis permits comparison of participant-specific transitions on the same input. In the central electrode region, the electrode with the largest mean fitted response was not the one with the largest cross-half covariance of participant deviations. This descriptive result does not identify a neural source or establish a physiological effect. The 40-coordinate transition predicted the next state more accurately under Gaussian log loss than a participant-specific mean at the same post-cue time in every split. For dimension selection, both analytic criteria selected the upper limit of the candidate range in all splits, while trial CV selected smaller fits with comparable or lower mean held-out loss. When independent trials are available for validation, checking the held-out loss curve makes it possible to distinguish continued gains at the upper boundary from a flat or increasing loss curve. Because the forward--backward filter uses samples on both sides of each
time point, the filtered EEG at the forecast origin can depend on later
raw samples. The reported 50-ms comparisons therefore assess
retrospective prediction of preprocessed EEG states.

The fitted transitions provide a common representation of how spatial patterns evolve across subjects. This representation can serve as input to a separate analysis. For example, a principal component analysis of the fitted transition operators, expressed in common coordinates, could summarize how subjects differ in their dynamics. Regression could then relate these summaries to a subject-level variable such as reaction time, if measured. We do not fit or evaluate such a model here. A dimension that predicts the next state well need not preserve the variation needed to explain an external outcome; that task would require its own selection and validation criterion.

The present result concerns a fixed observation grid, independent trials within each observed subject, and one-step prediction under a Gaussian working loss. It does not cover prediction for a new subject, consecutive trials with dependence, or a growing spatial grid. The model allows different subjects to have different transitions in common coordinates; it does not estimate a separate transition for each trial or decompose the variation of transition operators into levels.

\section*{Acknowledgments}
This work was supported by JSPS KAKENHI Grant-in-Aid for Scientific Research (B), Grant Number 23K28042, and MEXT KAKENHI Grant-in-Aid for Transformative Research Areas (A), Grant Number 25H01464. The held-out EEG prediction analyses used the AOBA-S supercomputer at the Cyberscience Center, Tohoku University.

\section*{Data availability}
The EEG Motor Movement/Imagery Dataset (version 1.0.0) is available from PhysioNet (\href{https://doi.org/10.13026/C28G6P}{DOI: 10.13026/C28G6P}).

\section*{Declaration of generative AI and AI-assisted technologies in the manuscript preparation process}
The author used ChatGPT (OpenAI) to assist with editing the text of the manuscript. The author reviewed and edited the resulting text and takes full responsibility for the content.

\end{document}